\documentclass[aps,prb,twocolumn,superscriptaddress,longbibliography]{revtex4-2}

\usepackage[T1]{fontenc}
\usepackage[utf8]{inputenc}
\usepackage{lmodern}
\usepackage{amsmath,amssymb,bm}
\usepackage{graphicx}
\usepackage{booktabs}
\usepackage{siunitx}
\usepackage{xcolor}
\usepackage{listings}
\usepackage{tikz}
\usetikzlibrary{positioning,arrows.meta,shapes.geometric,fit,backgrounds,calc,shadows}
\usepackage[hidelinks]{hyperref}

\DeclareSIUnit\wavenumber{\per\centi\metre}
\newcommand{\RS}{\textsc{RamanSuite}}
\newcommand{\cm}{\si{\wavenumber}}

\newcommand{\figfile}[2][\linewidth]{%
  \IfFileExists{figures/#2}%
    {\includegraphics[width=#1]{figures/#2}}%
    {\fbox{\parbox[c][3.5cm][c]{0.87\linewidth}{\centering
       \texttt{figures/\detokenize{#2}}\par(not yet produced)}}}}

\newcommand{\pcell}[2]{\parbox[t]{#1}{\raggedright #2\strut}}

\definecolor{rsaccent}{RGB}{33,92,158}
\definecolor{rsline}{RGB}{70,78,92}
\tikzset{
  rsfig/.style={
    font=\sffamily\small,
    every node/.append style={
      execute at begin node={\hyphenpenalty=10000\exhyphenpenalty=10000}},
  },
  rsstep/.style={
    draw=rsaccent!55, fill=rsaccent!8, rounded corners=4pt, align=center,
    minimum height=0.95cm, inner sep=4pt,
    drop shadow={opacity=0.18, shadow xshift=0.6pt, shadow yshift=-0.8pt}},
  rsend/.style={
    draw=rsaccent, fill=rsaccent, text=white, font=\sffamily\small\bfseries,
    rounded corners=4pt, align=center, minimum height=0.95cm, inner sep=4pt,
    drop shadow={opacity=0.22, shadow xshift=0.6pt, shadow yshift=-0.8pt}},
  rsplain/.style={
    draw=rsline!45, fill=white, rounded corners=4pt, align=center,
    minimum height=0.95cm, inner sep=4pt,
    drop shadow={opacity=0.15, shadow xshift=0.6pt, shadow yshift=-0.8pt}},
  rsbadge/.style={
    circle, fill=rsaccent, text=white, font=\sffamily\scriptsize\bfseries,
    inner sep=0pt, minimum size=4.6mm},
  rsnote/.style={font=\sffamily\footnotesize\itshape, text=rsline!85},
  rsarrow/.style={-{Latex[length=5pt, width=4pt]}, line width=0.9pt, draw=rsline!80},
  rsloop/.style={-{Latex[length=5pt, width=4pt]}, line width=0.9pt, draw=rsaccent,
                 rounded corners=5pt},
}

\begin{document}

% =====================================================================
%  Title and abstract
% =====================================================================
\title{RamanSuite: From Spectral Correction to Lineshape Fitting and Analysis of Temperature-Dependent Phonon Lineshapes}
\author{Shubham Farswan}
\email{phz238329@physics.iitd.ac.in}
\affiliation{Q$^2$ Lab, Department of Physics, Indian Institute of Technology Delhi, Hauz Khas, New Delhi 110016, India}

\author{Kaushik Sen}
\email{kaushik.sen@physics.iitd.ac.in}
\affiliation{Q$^2$ Lab, Department of Physics, Indian Institute of Technology Delhi, Hauz Khas, New Delhi 110016, India}
\date{\today}

\begin{abstract}

  Raman spectroscopy is an inelastic light-scattering technique that probes low-energy excitations, most prominently vibrations, in systems ranging from molecules and biological tissue to minerals and quantum materials. The frequencies (Raman shifts), linewidths, and intensities of these excitations, together with broad scattering continua, encode their energies, lifetimes, and couplings to other degrees of freedom. Tracking them as a function of external parameters, such as temperature, reveals how the excitations interact and how the system evolves across structural, electronic, and other phase transitions. Extracting this information quantitatively requires correcting for instrumental effects and modelling the intrinsic Raman response with physically motivated lineshapes. Here, we introduce RamanSuite, an open-source, GUI-based MATLAB application and library that combines spectral pre-processing, instrumental corrections, constrained multipeak fitting with uncertainty estimation, and analysis of temperature-dependent phonon lineshapes in a single workflow. It supports Lorentzian, Voigt, Fano, and damped-harmonic-oscillator lineshapes with configurable backgrounds, tracks modes across multiple spectra, and extracts peak positions, linewidths, and spectral weights as functions of temperature or another external variable. These trends can then be analysed with built-in phenomenological and critical-scaling models or with user-defined ones. RamanSuite thus provides a reproducible and extensible framework for quantitative Raman spectroscopy, from calibrated spectra to physically interpretable parameters.

\end{abstract}


\maketitle

% =====================================================================
%  I  INTRODUCTION
% =====================================================================
\section{Introduction}
Raman scattering measures the imaginary part of a response function, $\chi''(\omega)$, whose peaks and continua reflect the vibrational and other low-energy excitations of the system. The frequency, linewidth, and intensity of each feature report the energy, lifetime, and coupling of the underlying excitation, and following them under varying external conditions turns Raman spectroscopy into a quantitative probe. This work focuses on solid-state crystalline materials, where these quantities connect directly to microscopic physics. In a crystal, Raman scattering typically probes the zone-centre optical phonon modes whose frequency $\omega$ and linewidth $\Gamma$ are set by the real and imaginary parts of the phonon self-energy. As functions of thermodynamic variables such as temperature, pressure, or magnetic field, these parameters reveal the anharmonic decay of an optical phonon into lower-energy phonons\cite{Klemens1966,Balkanski1983}, the change of force constants with volume\cite{Baroni2001,Menendez1984}, the coupling of the lattice to magnetic order\cite{Lockwood1988,Granado1999}, and the interference of a phonon with an electronic or magnetic continuum\cite{Fano1961}. Beyond positions and widths, the integrated intensities and spectral weights of sharp modes, broad continua, and other low-energy excitations track the evolution of lattice, spin, charge, and other collective degrees of freedom, particularly across phase transitions \cite{FleuryLoudon1968,DevereauxHackl2007,Scott1974}. In any system, these changes are often subtle and must be followed across large datasets measured against temperature or another external variable, so resolving them requires consistent spectral fitting, reliable uncertainty estimates, and careful control of instrumental resolution and calibration. The tools presented here are therefore not specific to solids and apply to Raman data from any system.

What the spectrometer records, however, is not $\chi''$ itself. It is $\chi''$ multiplied by the thermal population factor\cite{HayesLoudon1978} and by the spectral response of the grating, detector, and edge/notch filter\cite{Choquette2007}, broadened by the instrumental lineshape, shifted by calibration errors in the Raman shift axis ($x$-axis) \cite{ASTME1840,Hutsebaut2005}, and superimposed on dark signal and noise. Each of these factors vary with the Raman shift, and the thermal population factor depends on temperature. Therefore, the untreated raw data create obstacles to extract meaningful microscopic physics in the systems. 

Correcting these contributions is therefore a prerequisite for quantitative analysis, and several tools address parts of this problem. Raman preprocessing has been studied extensively for chemometrics and biospectroscopy\cite{Bocklitz2011,Ryabchykov2018}, and two open workflows have appeared recently. Kizilov \emph{et al.}\cite{Kizilov2026} assemble despiking, replicate averaging, asymmetric least-squares baseline removal, Savitzky-Golay smoothing, and iterative Voigt fitting into a modular Python pipeline for single spectra of pharmaceutical and polymer samples. Georgiev \emph{et al.}\cite{Georgiev2025} focus on harmonising spectra between instruments by calibrating their wavenumber and intensity axes. General fitting programs\cite{Wojdyr2010,Newville2014} provide flexible least-squares engines. None of these, however, combines instrument-response and population-factor correction, physically motivated lineshapes, uncertainty propagation, and mode tracking across a temperature-dependent series, which is what quantitative studies under varying external conditions require.
The Raman response of a material can be modified by external thermodynamic variables, including temperature, pressure, magnetic field, and electric field, each of which acts on the underlying Hamiltonian through distinct interactions. These perturbations may also be coupled through magnetoelectric, magnetoelastic, and electromechanical effects. Although their influence can sometimes be compared through characteristic energy scales, they couple to different conjugate variables and are not, in general, interchangeable. RamanSuite therefore treats the external variable generically: any of these quantities can define the measurement series, and the same corrections, fits, and mode tracking apply. In this work, we illustrate the framework with temperature-dependent measurements, because temperature is the most widely accessible control parameter, probes lattice dynamics and other low-energy excitations over a broad range of thermal energies, and enters the measured intensity directly through the population factor.

 Unlike the single-spectrum preprocessing above, a temperature series measured on a solid asks a different question: how much the self-energy of an excitation, typically a phonon, changes, and whether the change comes from anharmonic decay, from coupling to magnetic or electronic degrees of freedom, or from an error in the correction. Three requirements follow from that question and separate it from general preprocessing.
 First, the background has to be identified before it is treated. In correlated and magnetic solids, a broad electronic or magnetic continuum is part of $\chi''$\cite{DevereauxHackl2007}, and a phonon coupled to it is asymmetric\cite{Fano1961}; removing it with an empirical baseline removes physics and biases the asymmetry. A fluorescence background, as in most molecular and biological spectra, is not Raman scattering, and removing it, for example by asymmetric least squares\cite{EilersBoelens2005,ZhangChenLiang2010}, is legitimate.
 Second, the thermal population factor introduced above holds for any excitation in equilibrium, whether phonons, magnons, or electron--hole continua, and must be divided out at the temperature of each spectrum before intensities are compared.
 Third, every number that enters a physical fit must carry an error, and the fit must report when that error is meaningless.
 \RS\ converts Raman spectra measured as a function of temperature, or of another external variable, into response functions and self-energy trends, and keeps the instrumental corrections, continua, constraints, parameter errors, and analysis provenance with every result. We write the measured spectrum as a physical model, remove each instrumental factor in a recorded step, fit $\chi''$ with phonon lineshapes and physically motivated continua, and fit its temperature dependence with standard self-energy, critical-scaling, or user-defined models.
 Section~\ref{sec:model} sets out the physical model of the measured spectrum, Sec.~\ref{sec:inversion} the corrections that approximately invert it, Sec.~\ref{sec:fit} the lineshape fitting of the Raman response, and Sec.~\ref{sec:physics} the physical analysis of its temperature dependence. Section~\ref{sec:impl} describes the software, and Sec.~\ref{sec:validation} demonstrates it on TbFeO$_3$.

% =====================================================================
%  II  PHYSICAL MODEL
% =====================================================================
\section{Physical model}
\label{sec:model}

\subsection{The measured spectrum}

We write the counts recorded in spectral channel $i$ (one binned detector column) of a spectrum taken at temperature $T$ as
\begin{equation}
  I_\text{meas}(\tilde\omega_i, T) = S_i(T) + D_i + \varepsilon_i,
  \label{eq:meas}
\end{equation}
where $D_i$ is the dark signal, $\varepsilon_i$ the noise, and
\begin{equation}
  S_i(T) = R(\omega_i)\,\big[n(\omega_i,T)+1\big]\,
           \big(\chi''\!\otimes g\big)(\omega_i, T)
  \label{eq:signal}
\end{equation}
the expected Raman signal on the Stokes side.
Here $R(\omega)$ is the relative spectral response, $n$ the Bose-Einstein occupation, and $g$ the instrumental line shape; on the anti-Stokes side, $n+1$ is replaced by $n$.
The Raman shift assigned to the channel by the spectrometer, $\tilde\omega_i$, differs from the true shift $\omega_i$ by the calibration offset $\delta$,
\begin{equation}
  \tilde\omega_i = \omega_i - \delta.
  \label{eq:axis}
\end{equation}

Equation~\eqref{eq:signal} takes $R$ and $n+1$ outside the convolution because both vary slowly on the scale of the instrumental width; the approximation fails only close to the laser line and at the edge-filter cutoff.
The response $R$ depends on the absolute wavelength of the scattered light, so as a function of Raman shift it must be determined separately for each laser line.
The temperature entering $n$ is that of the illuminated volume, which laser heating can raise above the sensor reading; where both sides of the spectrum are measured, the Stokes/anti-Stokes intensity ratio provides an independent check.
Cosmic-ray spikes are not part of the model and should be removed before analysis.

\subsection{Noise}

The noise $\varepsilon_i$ has zero mean and arises from photon detection, dark current, and detector readout.
For a CCD, with counts expressed in photoelectrons and these contributions statistically independent, their variances add\cite{Jahn2021}:
\begin{equation}
  \sigma_i^2 = S_i + D_i + \sigma_\text{read}^2.
  \label{eq:noise}
\end{equation}
The first two terms are the shot noise of the signal and of the dark current, each with a Poisson variance equal to its expected counts; the third is the read noise, which does not depend on the signal.
Because $\sigma_i$ varies with the signal from channel to channel, the noise is heteroscedastic, and a least-squares fit should scale each residual by $w_i = 1/\sigma_i$.
Where the signal shot noise dominates, $\sigma_i^2 \approx S_i$, which motivates the Poisson weights of Sec.~\ref{sec:fit}; where read noise dominates, $\sigma_i$ is nearly constant and the weights become uniform.

\subsection{The Raman response}

The quantity of interest in Eq.~\eqref{eq:meas} is $\chi''$, which we model as a sum of mode terms (phonons, magnons, or other excitations) on one or more continua,
\begin{equation}
  \chi''(\omega,T) = \sum_j \chi''_j(\omega;\omega_j,\Gamma_j,A_j,\ldots) + \chi''_\text{cont}(\omega,T).
  \label{eq:chi}
\end{equation}

A weakly damped mode is a Lorentzian of full width $\Gamma_j$, which sets the lifetime $\tau_j = 1/(2\pi c\,\Gamma_j) \approx \SI{5.3}{\pico\second}/(\Gamma_j/\si{\wavenumber})$.
The instrumental convolution in Eq.~\eqref{eq:meas} is implemented by fitting a Voigt profile, the convolution of the intrinsic Lorentzian with a Gaussian of width $w_G$.
$w_G$ can be fixed to the measured instrumental resolution, so that the fitted Lorentzian width is the intrinsic $\Gamma_j$; where inhomogeneous broadening is present, $w_G$ may be freed, but should not fall below the resolution.
Three widths must therefore be distinguished: the \emph{instrumental resolution}, characterised by the width of the instrument response function; the \emph{fitted Gaussian width} $w_G$, which contains the instrumental and any inhomogeneous broadening; and the \emph{intrinsic Lorentzian width} $\Gamma_j$, which reflects homogeneous broadening and enters Eq.~\eqref{eq:klemensg} (Sec.~\ref{sec:physics}).

Because $\chi''$ is odd in $\omega$, the Lorentzian is accurate only for $\omega_j \gg \Gamma_j$.
A strongly damped or soft mode is therefore described by the damped harmonic oscillator\cite{Scott1974},
\begin{equation}
  \chi''_\text{DHO}(\omega) = \frac{A_j\,\Gamma_j\,\omega_j^2\,\omega}{(\omega^2-\omega_j^2)^2 + \Gamma_j^2\omega^2},
  \label{eq:dho}
\end{equation}
which is odd in $\omega$ and vanishes at $\omega = 0$.
A mode that interferes with a continuum takes the Fano form\cite{Fano1961}
\begin{equation}
  \chi''_\text{Fano}(\omega) = A_j\,\frac{(q+\epsilon)^2}{q^2(1+\epsilon^2)}, \qquad \epsilon = \frac{2(\omega-\omega_j)}{\Gamma_j},
  \label{eq:fano}
\end{equation}
where $1/q$ measures the strength of the coupling and the symmetric Lorentzian is recovered as $|q|\to\infty$; the Breit-Wigner-Fano form of Ref.~\onlinecite{Ferrari2000} is provided separately, following the convention common in Raman studies of carbon materials.

The continuum is described by physically motivated forms: a relaxational (quasi-elastic, Drude) term $A\,\omega\,\Gamma/(\omega^2+\Gamma^2)$ or the marginal-Fermi-liquid form\cite{Varma1989,DevereauxHackl2007,Sen2020}, with polynomials and broad non-negative Gaussians available where no physically motivated form is known; a Bose-weighted continuum is provided for spectra that have not been corrected for the population factor.
These are fitted together with the modes, so that the asymmetry of a Fano line and the continuum it couples to are determined consistently.

% ---------------------------------------------------------------------
\subsection{The phonon self-energy}
\label{sec:selfenergy}

For phonons, whose frequency and width are set by the real and imaginary parts of the self-energy, the temperature dependence separates into contributions with different physical origins\cite{Menendez1984,Granado1999},
\begin{equation}
  \omega(T) = \omega_0 + \Delta\omega_\text{qh}(T) + \Delta\omega_\text{anh}(T) + \sum_{k=1}^{K}\Delta\omega_k(T),
  \label{eq:selfenergy}
\end{equation}
with a corresponding expression $\Gamma(T) = \Gamma_0 + \Gamma_\text{anh}(T) + \sum_{k}\Gamma_k(T)$ for the width.
The first three terms belong to the lattice itself: the bare harmonic frequency $\omega_0$, the shift from the change of volume ($\Delta\omega_\text{qh}$), and the shift from phonon--phonon interactions ($\Delta\omega_\text{anh}$).
Note that $\omega_0$ is not the measured frequency at $T=0$, which already contains the zero-point anharmonic contribution.

The quasi-harmonic term follows the lattice volume through the mode Gr\"uneisen parameter $\gamma=-\partial\ln\omega/\partial\ln V$,
\begin{equation}
  \Delta\omega_\text{qh}(T) = \omega_0\Big[\exp\!\Big(-\gamma\!\int_0^T\!\alpha_V(T')\,dT'\Big)-1\Big],
  \label{eq:qh}
\end{equation}
for a volume expansion coefficient $\alpha_V$ ($3\alpha$ for an isotropic solid), so a positive $\gamma$ softens the mode as the lattice expands\cite{Lucazeau2003}.
The anharmonic term describes the decay of the optical phonon into two (three-phonon) or three (four-phonon) lower-energy phonons\cite{Klemens1966,Balkanski1983},
\begin{align}
  \Delta\omega_\text{anh}(T) &= -C\,N_3(T) - D\,N_4(T), \label{eq:klemensw} \\
  \Gamma_\text{anh}(T) &= A\,N_3(T) + B\,N_4(T), \label{eq:klemensg}
\end{align}
with the occupation factors
\begin{equation}
  N_3 = 1 + \frac{2}{e^{x}-1}, \qquad
  N_4 = 1 + \frac{3}{e^{y}-1} + \frac{3}{(e^{y}-1)^2},
\end{equation}
$x = hc\omega_0/2k_BT$ and $y = hc\omega_0/3k_BT$; the Klemens form has $D=B=0$.
Where $\gamma$ and $\alpha_V(T)$ are known, $\Delta\omega_\text{qh}$ can be computed from Eq.~\eqref{eq:qh} and subtracted before Eq.~\eqref{eq:klemensw} is fitted; otherwise $C$ and $D$ absorb the volume contribution and should be read as effective parameters.

Each term of the sum is the coupling of the phonon to another degree of freedom of the solid that is active in the measured range, such as spins, conduction electrons, crystal-field levels of rare-earth ions, or orbital and charge order. These terms take familiar forms.
For spins, below a magnetic ordering temperature, the phonon modulation of the exchange gives, in the static limit, $\Delta\omega_\text{sp-ph} \propto \lambda\,\langle \mathbf{S}_i\cdot\mathbf{S}_j\rangle$\cite{BaltenspergerHelman1968}, which in mean field scales with the square of the sublattice magnetisation\cite{Lockwood1988,Granado1999,Laverdiere2006}.
For conduction electrons, the same kind of coupling shifts and broadens the phonon and, when the electronic continuum overlaps it, produces the Fano asymmetry of Eq.~\eqref{eq:fano}\cite{Fano1961,DevereauxHackl2007}. For discrete crystal-field (CF) excitations, the phonon self-energy exhibits a resonant enhancement when the CF
transition energy approaches the bare phonon energy,
provided that the coupling is symmetry allowed
\cite{Ye2021,Slimak2023}.
The standard procedure, which the workflow follows (Sec.~\ref{sec:physics}), fits Eqs.~\eqref{eq:klemensw}--\eqref{eq:klemensg} in a range where no term of the sum changes and attributes the deviation outside it to the sum.
When a single additional degree of freedom becomes active, for example spin order below $T_N$, the deviation is dominated by that term.
Its correlations, however, can persist above the transition, for spins through short-range order, so the reference range should lie well above it; otherwise the baseline absorbs part of the coupling and the extracted term is a lower bound.

% ---------------------------------------------------------------------
\subsection{Order parameters and spectral weight}

Beyond their frequencies and linewidths, the intensities and spectral weights of Raman excitations carry information about the evolution of lattice, magnetic, and electronic correlations.
Because the population factor has been divided out (Eq.~\eqref{eq:meas}), changes in $\chi''$ reflect the excitation spectrum itself: its scattering matrix elements, damping, or underlying correlations.
The integrated spectral weight over a selected interval,
\begin{equation}
  W(T)=\int_{\omega_1}^{\omega_2}\chi''(\omega,T)\,d\omega,
  \label{eq:weight}
\end{equation}
provides a compact measure of this temperature-dependent response.

In systems undergoing a continuous phase transition, the weight of certain symmetry-sensitive features may be related to the development of an order parameter $\eta(T)$, which near the transition temperature $T_c$ follows the critical scaling $\eta(T)\propto(1-T/T_c)^\beta$, with $\beta$ the order-parameter exponent.
When the relevant scattering amplitude is linear in $\eta$, the weight, being proportional to the squared matrix element, follows $W\propto\eta^2$, the same dependence that governs $\Delta\omega_\text{sp-ph}$ in Sec.~\ref{sec:selfenergy}.
This motivates the phenomenological form
\begin{equation}
  W(T)=W_0\left(1-\frac{T}{T_c}\right)^{2\beta}+W_\text{bg},
  \qquad T<T_c,
  \label{eq:critical}
\end{equation}
where $W_0$ is the amplitude of the ordering contribution and $W_\text{bg}$ a residual background.
This form applies when the order-parameter-induced scattering dominates; it is not universal for all Raman excitations.

For a feature that develops additional spectral weight on cooling, the contribution can instead be evaluated relative to a reference spectrum,
\begin{equation}
  \Delta W(T)=\left|\int_{\omega_1}^{\omega_2}
  \left[\chi''(\omega,T)-\chi''(\omega,T_\text{ref})\right]d\omega\right|,
  \label{eq:diffweight}
\end{equation}
where $T_\text{ref}$ is chosen above the range in which the feature develops.
This difference is meaningful only because the population factor has been removed from both spectra; it isolates the evolving contribution from a pre-existing background.
The extracted weight may then be examined for critical behaviour with Eq.~\eqref{eq:critical} when a physical connection to the order parameter is justified.
For broad continua, including multi-particle magnetic or electronic excitations, such scaling remains phenomenological unless supported by an appropriate microscopic model.

% ---------------------------------------------------------------------

% =====================================================================
%  III  CORRECTION OF THE SPECTRA
% =====================================================================
\section{Correction of the spectra}
\label{sec:inversion}

\begin{figure}[t]
  \centering
  \resizebox{0.85\columnwidth}{!}{% Fig. -- the corrections, in plain words (column width).
\begin{tikzpicture}[rsfig]
\def\gap{1.3}
\def\w{4.6cm}
\node[rsend,  text width=\w] (in)  at (0, 0)       {Measured spectrum};
\node[rsstep, text width=\w] (s1)  at (0, -1*\gap) {Remove the detector's dark signal};
\node[rsstep, text width=\w] (s2)  at (0, -2*\gap) {Correct the Raman-shift axis};
\node[rsstep, text width=\w] (s3)  at (0, -3*\gap) {Correct the instrument's sensitivity};
\node[rsstep, text width=\w, dashed] (op) at (0, -4*\gap) {Optional: remove a smooth baseline, normalise};
\node[rsstep, text width=\w] (s4)  at (0, -5*\gap) {Remove the thermal population};
\node[rsend,  text width=\w] (out) at (0, -6*\gap) {Raman response $\chi''(\omega)$};
\foreach \a/\b in {in/s1, s1/s2, s2/s3, s3/op, op/s4, s4/out}
    \draw[rsarrow] (\a) -- (\b);

% step numbers
\foreach \s/\n in {s1/1, s2/2, s3/3, s4/4}
    \node[rsbadge] at (\s.west) {\n};

% what each step uses
\foreach \s/\t in {s1/dark frame, s2/silicon line, s3/white lamp, s4/sample temperature}
{
    \draw[rsline!40, dashed] (\s.east) -- ++(0.35, 0);
    \node[rsnote, anchor=west] at ([xshift=0.4cm]\s.east) {\t};
}
\end{tikzpicture}}
  \caption{The correction steps, in the order they are applied, and the reference each one uses. The dashed step is optional.}
  \label{fig:corrflow}
\end{figure}
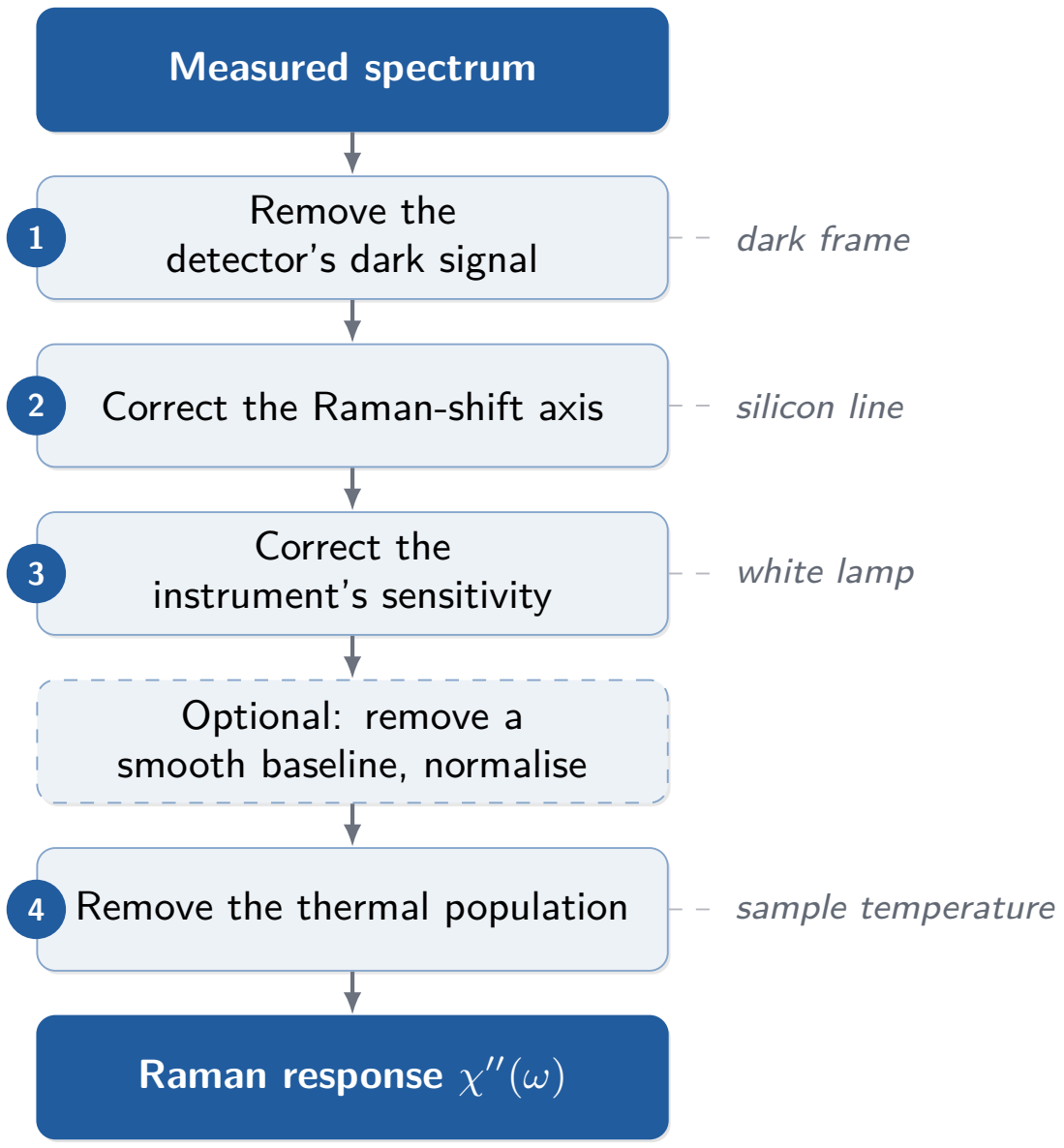

The corrections approximately invert the calibrated forward measurement model: they remove the factors of Eq.~\eqref{eq:meas} one at a time, in the order of Fig.~\ref{fig:corrflow}.
The inversion is approximate because the references are themselves measured, the response is smoothed, and the broadening $g$ is not deconvolved but carried into the fit.
Each step reads a named dataset and writes its result, together with its settings, to its own folder.
Every step can also be used on its own, so a measurement that needs only a dark subtraction does not have to pass through the whole chain.
Table~\ref{tab:corrections} lists the factor that each step removes.

\begin{table}[t]
  \centering
  \caption{Factors of Eq.~\eqref{eq:meas} and the step that removes each.}
  \label{tab:corrections}
  \footnotesize
  \begin{tabular}{lll}
    \toprule
    Factor & Step & Reference and method \\
    \midrule
    $D_i$        & Dark subtraction
                 & \pcell{4.6cm}{Dark frame, as measured or as a polynomial fit} \\
    $\delta$     & Calibration
                 & \pcell{4.6cm}{Fitted Si line (\SI{520.7}{\wavenumber}) or another known line} \\
    $R(\omega)$  & Instrument response
                 & \pcell{4.6cm}{Dark-corrected white light; lamp emission if known} \\
    $n+1$        & Bose--Einstein factor
                 & \pcell{4.6cm}{Temperature of each spectrum} \\
    $g$          & Lineshape fit
                 & \pcell{4.6cm}{Gaussian width $w_G$ of a Voigt, optionally fixed to the measured resolution} \\
    \bottomrule
  \end{tabular}
\end{table}

The dark signal is subtracted either as measured or as a low-order polynomial fitted to the dark frame, which reduces its noise but keeps its spectral shape.
Negative values left after the subtraction are kept, because setting them to zero would raise the noise floor and bias integrated intensities.

To calibrate the wavenumber axis, a reference line such as that of Si is fitted with a Lorentzian, Voigt, Gaussian or pseudo-Voigt profile, and its position is compared with the known value.
The difference $\delta$ gives the true shift, $\omega_i = \tilde\omega_i + \delta$ (Eq.~\eqref{eq:axis}), and is applied to all spectra recorded under the same conditions.
One line corrects a constant offset; several lines, available through the scripting interface, also correct the scale of the axis\cite{Hutsebaut2005,Ntziouni2022}.

The response $R(\omega)$ of the grating, detector, filters and other optics is measured with a white-light source, after subtracting its own dark signal, and divided by the emission spectrum of the source when this is known.
The response can be normalised and smoothed, by locally weighted regression (LOESS)\cite{Cleveland1979} or by a polynomial, and each spectrum is then divided by $R(\omega)$ interpolated onto the calibrated axis\cite{Choquette2007}.

Two further steps are optional.
A smooth background from fluorescence or a substrate can be removed by asymmetric least squares\cite{EilersBoelens2005,Baek2015}, and the spectra can be normalised.
Broad signals that carry physical information, such as electronic continua, are not removed here; they are fitted as part of the model (Sec.~\ref{sec:fit}).

Finally, the thermal population factor is removed.
The Stokes intensity is divided by $n(\omega,T)+1$ (the anti-Stokes intensity by $n(\omega,T)$), where
\begin{equation}
  n(\omega,T)=\frac{1}{e^{hc\omega/k_BT}-1}
  \label{eq:bose}
\end{equation}
and $T$ is the temperature recorded for each spectrum.
The function \texttt{expm1} keeps this accurate at small shifts.
The result is proportional to $\chi''(\omega,T)$.

The corrections change the intensities only and do not carry a per-point uncertainty.
Uncertainties enter at the fit, through the weights $w_i$ and the parameter covariance, and are passed on from there to the peak parameters and the temperature fits.
The uncertainty of the calibration offset is saved with the corrected data but is not added to the fitted peak positions.

% =====================================================================
%  IV  LINESHAPE FITTING
% =====================================================================
\section{Lineshape fitting}
\label{sec:fit}

% ---------------------------------------------------------------------
\subsection{Model and starting values}

The spectral model is constructed from a library of 22 components (Table~\ref{tab:components}), user-defined expressions, or plugins, following Eq.~\eqref{eq:chi}.
Voigt profiles are evaluated using the Faddeeva function\cite{Abrarov2011,Gautschi1970,Abrarov2015}.

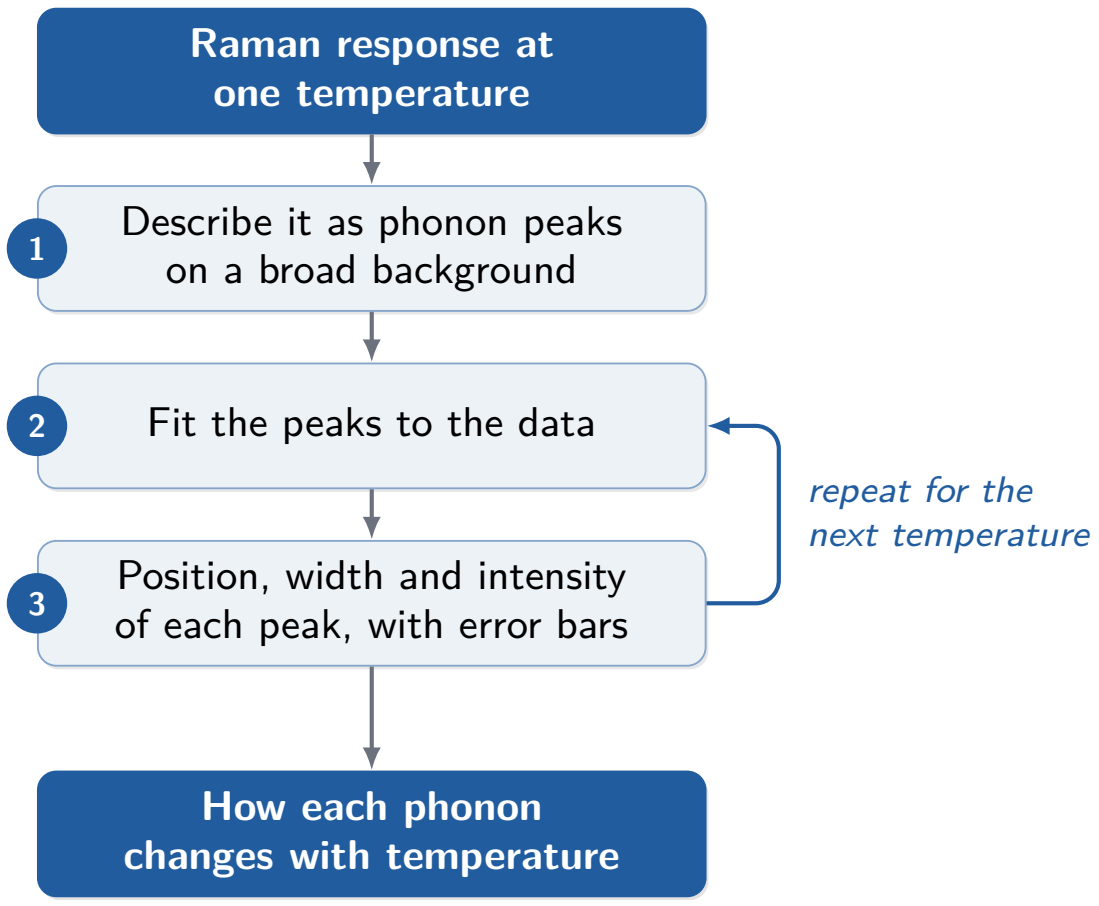
\begin{figure}[t]
  \centering
  \resizebox{0.85\columnwidth}{!}{% Fig. -- fitting one spectrum and following it through temperature (column width).
\begin{tikzpicture}[rsfig]
\def\gap{1.35}
\def\w{4.8cm}
\node[rsend,  text width=\w] (in)  at (0, 0)         {Raman response at one temperature};
\node[rsstep, text width=\w] (s1)  at (0, -1*\gap)   {Describe it as phonon peaks on a broad background};
\node[rsstep, text width=\w] (s2)  at (0, -2*\gap)   {Fit the peaks to the data};
\node[rsstep, text width=\w] (s3)  at (0, -3*\gap)   {Position, width and intensity of each peak, with error bars};
\node[rsend,  text width=\w] (out) at (0, -4.3*\gap) {How each phonon changes with temperature};
\foreach \a/\b in {in/s1, s1/s2, s2/s3, s3/out}
    \draw[rsarrow] (\a) -- (\b);

\foreach \s/\n in {s1/1, s2/2, s3/3}
    \node[rsbadge] at (\s.west) {\n};

% the fit at the next temperature starts from this result
\draw[rsloop] (s3.east) -- ++(0.55, 0) |- (s2.east);
\node[rsnote, text=rsaccent, align=left, anchor=west]
    at ([xshift=0.65cm]$(s2.east)!0.5!(s3.east)$) {repeat for the\\ next temperature};
\end{tikzpicture}}
  \caption{Fitting one spectrum and following each peak through the series: the result at one temperature is the starting point at the next.}
  \label{fig:fit}
\end{figure}

A model can be built in two ways.
In the manual route, the user chooses peaks and backgrounds from separate lists and adds them to the model, or clicks on the spectrum to place a peak at that position.
Each peak can then be dragged on the plot to adjust its position and height, and its starting values, bounds and constraints can be edited in a parameter table.
In the automatic route, peak positions are estimated from Savitzky--Golay derivatives\cite{SavitzkyGolay1964}, and a candidate is kept only if it stands clearly above the noise, by default three times the noise level.
The search is repeated at several smoothing widths, so that both sharp lines and broad bands are found, and changes in curvature reveal shoulders of overlapping peaks.
The two routes can be combined: an automatic model can be edited by hand before fitting.
Smoothing is used only to find the peaks; the fit itself is performed on the unsmoothed spectra.
Once the model describes one spectrum, the whole series is fitted, each spectrum starting from the result of the previous one (Fig.~\ref{fig:fit}).

\begin{table*}[t]
  \centering
  \caption{Built-in components: 22 for $\chi''(\omega)$ and 10 for temperature dependences.
    $x_c$ is the centre, $w$ the FWHM and $A$ the height (the area for the Voigt).}
  \label{tab:components}
  \footnotesize
  \begin{tabular}{lll}
    \toprule
    Kind            & Name                                   & Form and physical use \\
    \midrule
    Phonon (7)      & Lorentzian                             & $A/[1+4(\omega-x_c)^2/w^2]$; weakly damped phonon, $w = \Gamma$ \\
                    & Voigt                                  & Lorentzian $\otimes$ Gaussian ($w_L$, $w_G$); intrinsic width plus instrumental broadening \\
                    & Gaussian, pseudo-Voigt                 & Resolution-limited lines; fast approximation to the Voigt \\
                    & Fano\cite{Fano1961}                    & Eq.~\eqref{eq:fano}; phonon coupled to a continuum \\
                    & DHO                                    & Eq.~\eqref{eq:dho}; overdamped or soft mode \\
                    & Breit--Wigner--Fano\cite{Ferrari2000}  & Convention used for carbon \\
    Continuum (15)  & Physically motivated                   & Relaxational (Drude), marginal Fermi liquid, Bose--Einstein-weighted continuum \\
                    & Empirical                              & Polynomials, exponential tail, power laws, broad non-negative Gaussian, logistic plateau, \\
                    &                                        & sigmoid edge, stretched exponential, Gaussian hump \\
    Trend (10)      & Anharmonic                             & Klemens and Balkanski $\omega(T)$ and $\Gamma(T)$, Eqs.~\eqref{eq:klemensw}--\eqref{eq:klemensg} \\
                    & Critical                               & Landau $A(T_c-T)^{2\beta}+C$; power law $M_0(1-T/T_c)^\beta+C$ \\
                    & Plain                                  & $A T^n + c_0$; constant; linear; exponential decay \\
    \bottomrule
  \end{tabular}
\end{table*}

% ---------------------------------------------------------------------
\subsection{Constraints and the continuum}

Each parameter can be free, fixed, kept within bounds, or tied to another parameter.
Fixed and tied parameters are removed before the optimisation, so the degrees of freedom, and with them the uncertainties, $\chi^2_\nu$, AIC and BIC, count only the parameters that are actually fitted.

A fitted continuum $b(\omega)$ can drift above the data or below zero.
To prevent this, each continuum term can be kept non-negative, the total continuum can be kept below the measured intensity, or both.
These conditions are added to the least-squares sum as penalty terms,
\begin{equation}
\begin{aligned}
\mathcal{L} = &\sum_i [w_i(f_i-y_i)]^2
 + \lambda^2\sum_i [w_i\max(0,b_i-y_i)]^2 \\
 &+ \lambda^2\sum_k\sum_i [w_i\max(0,-b_{k,i})]^2,
\end{aligned}
\label{eq:bgpenalty}
\end{equation}
where $b=\sum_k b_k$ is the sum of the continuum terms.
The penalty weight starts at $\lambda=10^3$ and is raised tenfold until no point breaks the condition.
Because the penalty is zero once the conditions hold, the reported uncertainties and goodness of fit are those of the ordinary fit.
The idea is related to asymmetric least-squares baseline estimation\cite{EilersBoelens2005,Kizilov2026}, but here the continuum is fitted together with the peaks instead of being removed beforehand.
% ---------------------------------------------------------------------
\subsection{Solver and errors}

The fit is solved by a trust-region reflective least-squares algorithm, using analytic derivatives of the components where available.
When the MATLAB Optimization Toolbox is not installed, a bounded Nelder--Mead method is used instead\cite{NelderMead1965}.
To reduce the risk of ending in a local minimum, the fit can be repeated from several randomly shifted starting values, and the best result is kept.

Each data point enters the fit with a weight $w_i$.
By default all points are weighted equally ($w_i=1$).
Alternatively, Poisson weights $w_i = 1/\sqrt{y_i}$ reflect the counting noise of the detector, so that strong peaks do not dominate weak features.
Because these weights assume intensities in detector counts, Poisson weighting should be used on unnormalised spectra; after division by the instrument response and the Bose factor it is an approximation.

Parameter uncertainties are taken from the covariance matrix,
\begin{equation}
    \mathbf{C} =
    (\mathbf{J}^{\mathsf{T}}\mathbf{J})^{-1}\,
    \frac{\sum_i [w_i(f_i-y_i)]^2}{n-p},
    \label{eq:cov}
\end{equation}
where $\mathbf{J}$ is the Jacobian of the weighted residuals, $n$ is the number of data points, and $p$ is the number of free parameters.
The second factor is the reduced chi-squared, so the uncertainties reflect the actual scatter of the data about the fit.
A parameter that ends on one of its bounds is flagged, and no uncertainty is reported for it, because its value is set by the bound rather than by the data.
If requested, such bounds are widened by a tenth of their range, never beyond the physical limits of the component, and the fit is repeated; a new fit is kept only if $\chi^2_\nu$ improves.

Fit quality is judged from the residuals, the coefficient of determination $R^2$, the reduced chi-squared $\chi^2_\nu$, and the Akaike and Bayesian information criteria (AIC, BIC)\cite{Akaike1974,Spiess2010}.
$\chi^2_\nu$, AIC and BIC are computed from the weighted residuals and are used to compare models fitted to the same spectrum with the same weighting; the model with the lower AIC or BIC is preferred.
Peak height, full width at half maximum (FWHM) and integrated area are measured directly on the fitted profile, and the peak position is taken from the fitted centre.
Their uncertainties follow from the full covariance matrix, so correlations between parameters, such as between the Gaussian and Lorentzian widths of a Voigt, are included.
In this way the same quantities are reported, with the same meaning, for every lineshape, including Lorentzian, Voigt, Fano and damped harmonic oscillator (DHO) profiles.

% =====================================================================
%  V  PHYSICAL ANALYSIS
% =====================================================================
\section{Physical analysis of the temperature dependence}
\label{sec:physics}

The fitted peak positions, linewidths and spectral weights, together with their uncertainties, describe how the Raman excitations change with temperature or another experimental parameter.
These quantities are fitted with the physical models of Sec.~\ref{sec:model}, or with expressions written by the user, using the same fitting engine and uncertainty estimation as the spectra.
Each point is weighted by the inverse of its uncertainty from the spectral fit.

Temperature-dependent frequencies and linewidths are described by anharmonic decay into three phonons (Klemens) or into three and four phonons (Balkanski).
In the linewidth model the bare frequency $\omega_0$ is held fixed, by default at the value from the frequency fit or the lowest-temperature peak position, because it cannot be determined from linewidths alone.
Whether the four-phonon term is needed is decided by comparing the two fits through the Akaike information criterion: the extra term is accepted only if it lowers AIC by more than two.
A fit can be limited to a chosen temperature range; the model is then drawn as a solid line inside that range and as a dotted line outside it, so that extrapolation is clearly visible.
Deviations from the anharmonic curve may point to additional interactions, such as spin--phonon coupling.
These can be examined with a user-defined model, for example by adding to Eq.~\eqref{eq:klemensw} a term proportional to the square of the order parameter below the ordering temperature.

Phase transitions are analysed with order-parameter models, either the Landau form for quantities that scale as the square of the order parameter, such as intensities and spectral weights, or a power law for quantities linear in it, such as a splitting or a shift.
Because the transition temperature, the exponent and the amplitude are often strongly correlated, the software reports the full correlation matrix and warns when two parameters are correlated above 0.98.
It also warns when fewer than three fitted points lie above the fitted transition temperature, since the transition is then not constrained by the data.

The spectral weight $W$ is defined as the integrated
intensity over a user-selected spectral interval and
is evaluated numerically using the trapezoidal rule,
following optional linear baseline subtraction.
Spectral weights can be fitted with the same physical models as the peak parameters.
To look for links between Raman anomalies and other physical properties, the spectral weight can be compared with magnetic, dielectric or transport measurements.
Changes relative to a reference temperature $T_{\mathrm{ref}}$ are defined as
\begin{equation}
\begin{aligned}
    \Delta W(T) &= \left|W(T)-W(T_{\mathrm{ref}})\right|,\\
    \Delta X(T) &= \left|X(T)-X(T_{\mathrm{ref}})\right|,
\end{aligned}
\label{eq:relative}
\end{equation}
where $X$ is the independently measured quantity; the relative change of $W$ in percent is also reported.
The external data are interpolated onto the Raman temperatures only within their measured range, so no values are extrapolated.
This allows anomalies, onset temperatures and trends to be compared directly.
A correlated behaviour may point to a common underlying interaction, but on its own it does not establish a causal link.

% =====================================================================
%  VI  SOFTWARE IMPLEMENTATION
% =====================================================================
\section{Software Implementation}
\label{sec:impl}

\begin{figure}[t]
  \centering
  \resizebox{\columnwidth}{!}{% Fig. -- how the program is put together, in plain words (column width).
\begin{tikzpicture}[rsfig]
\node[rsplain, text width=3.0cm] (win) at (-1.95, 0)   {Point-and-click window};
\node[rsplain, text width=3.0cm] (scr) at ( 1.95, 0)   {Your own scripts};
\node[rsend,   text width=7.0cm] (lib) at ( 0, -1.8)   {One analysis library\\[2pt]
    {\normalfont\sffamily\footnotesize corrections \,$\cdot$\, fitting \,$\cdot$\, physics models}};
\node[rsstep,  text width=7.0cm] (dsk) at ( 0, -3.6)   {\textbf{Project folder}\\[2pt]
    {\footnotesize every result saved with how it was made}};
\draw[rsarrow] (win) -- (win |- lib.north);
\draw[rsarrow] (scr) -- (scr |- lib.north);
\draw[rsarrow] (lib) -- (dsk);
\end{tikzpicture}}
  \caption{How \RS\ is organised.
    The window and the user's own scripts use the same analysis library, so anything done by clicking can be repeated as a script.
    All results go to one project folder.}
  \label{fig:arch}
\end{figure}
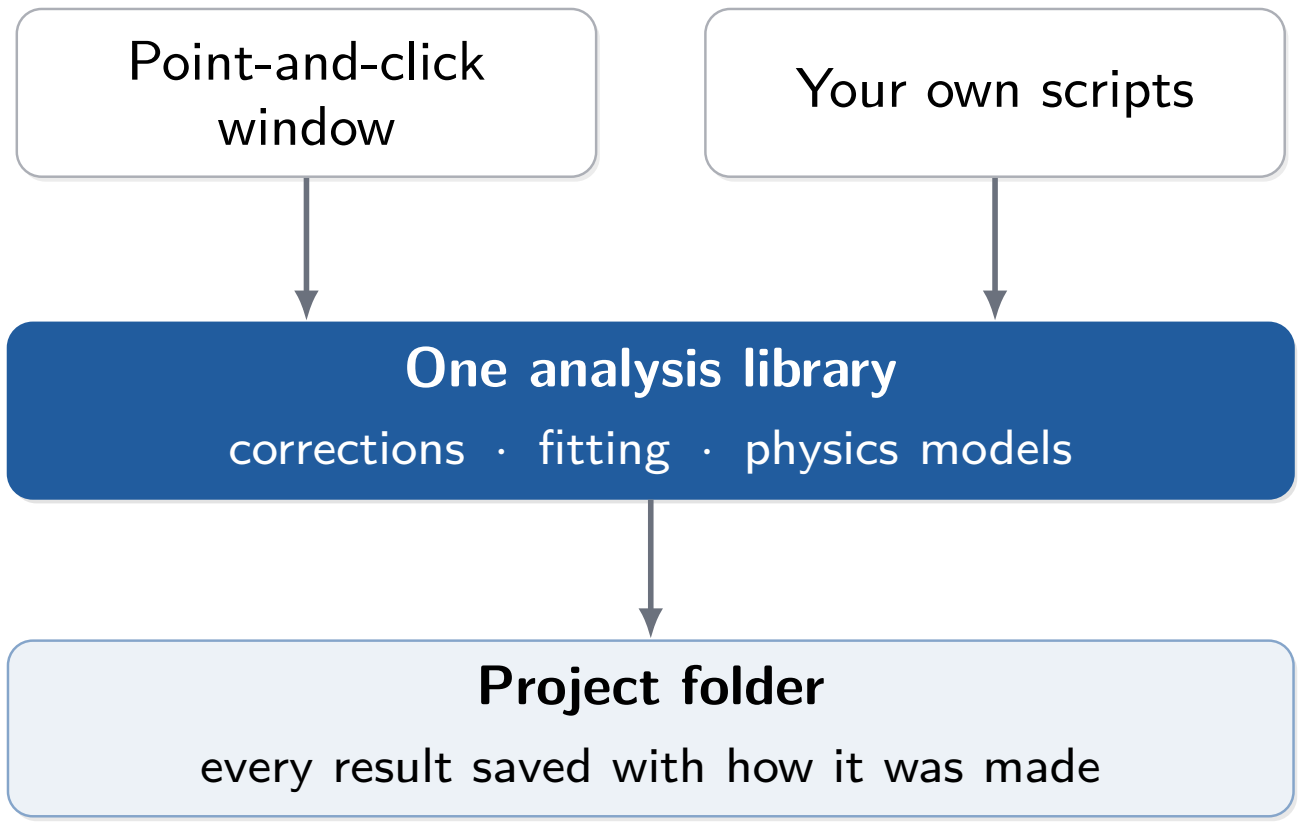

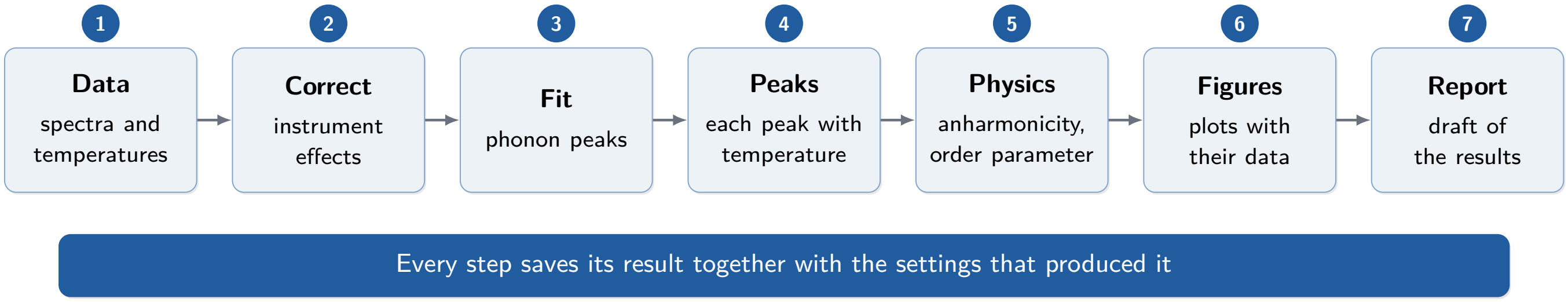
\begin{figure*}[t]
  \centering
  \resizebox{\textwidth}{!}{% Fig. -- the seven steps of an analysis, in plain words (full width).
\begin{tikzpicture}[rsfig, node distance=0.42cm]
\tikzset{stage/.style={rsstep, text width=2.05cm, minimum height=1.75cm}}
\node[stage] (s1) {\textbf{Data}\\[3pt] {\footnotesize spectra and temperatures}};
\node[stage, right=of s1] (s2) {\textbf{Correct}\\[3pt] {\footnotesize instrument effects}};
\node[stage, right=of s2] (s3) {\textbf{Fit}\\[3pt] {\footnotesize phonon peaks}};
\node[stage, right=of s3] (s4) {\textbf{Peaks}\\[3pt] {\footnotesize each peak with temperature}};
\node[stage, right=of s4] (s5) {\textbf{Physics}\\[3pt] {\footnotesize anharmonicity, order parameter}};
\node[stage, right=of s5] (s6) {\textbf{Figures}\\[3pt] {\footnotesize plots with their data}};
\node[stage, right=of s6] (s7) {\textbf{Report}\\[3pt] {\footnotesize draft of the results}};
\foreach \a/\b in {s1/s2, s2/s3, s3/s4, s4/s5, s5/s6, s6/s7}
    \draw[rsarrow] (\a) -- (\b);
\foreach \n in {1,...,7}
    \node[rsbadge, anchor=south] at ([yshift=1.5pt]s\n.north) {\n};

\node[rsend, font=\sffamily\small, below=0.5cm of s4, minimum width=17.6cm,
      minimum height=0.75cm]
    {Every step saves its result together with the settings that produced it};
\end{tikzpicture}}
  \caption{The seven stages of an analysis in \RS, from loading the spectra to a written draft.
    Every stage saves its result with the settings that produced it, so the analysis can be checked and repeated.}
  \label{fig:pipeline}
\end{figure*}

\RS\ is written in MATLAB as a modular library with a graphical user interface built on top of it (Fig.~\ref{fig:arch}).
The interface guides the analysis through seven stages: Data, Correct, Fit, Peaks, Physics, Figures and Report (Fig.~\ref{fig:pipeline}).
Every action in the interface calls the same library functions, so any analysis can also be run and repeated as a script.
Spectra are held in a \texttt{SpectrumSet}, which stores the spectra together with a table of metadata, such as temperature, pressure, magnetic field, time or position, so that temperature series, line scans, two-dimensional maps and kinetic measurements are handled in the same way.

All results are written to a single project folder with a fixed structure.
Each output is saved together with the settings that produced it, so that every step of an analysis can be traced and repeated.
Figures are exported together with the numbers they show and a short record of how they were made.
When the Parallel Computing Toolbox is available, independent tasks, such as corrections of large datasets, repeated fits from different starting values, and batch fits that do not pass results from one spectrum to the next, run in parallel.
\RS\ is distributed as a MATLAB add-on.

% =====================================================================
%  VII  DEMONSTRATION
% =====================================================================
\section{Demonstration: TbFeO$_3$}
\label{sec:validation}

As a demonstration, \RS\ was applied to 20 Raman spectra of TbFeO$_3$ recorded with 633~nm excitation between 10 and 300~K.
The spectra were corrected as in Sec.~\ref{sec:inversion} and fitted over 66-760~\cm\ with Poisson weights (Sec.~\ref{sec:fit}).
The model contains 23 phonon lines (21 Lorentzians and 2 Voigt profiles) on a smooth background, with 81 free parameters.
All spectra were fitted in one batch, each fit starting from the same model parameters.

\begin{figure}[t]
  \centering
  \figfile{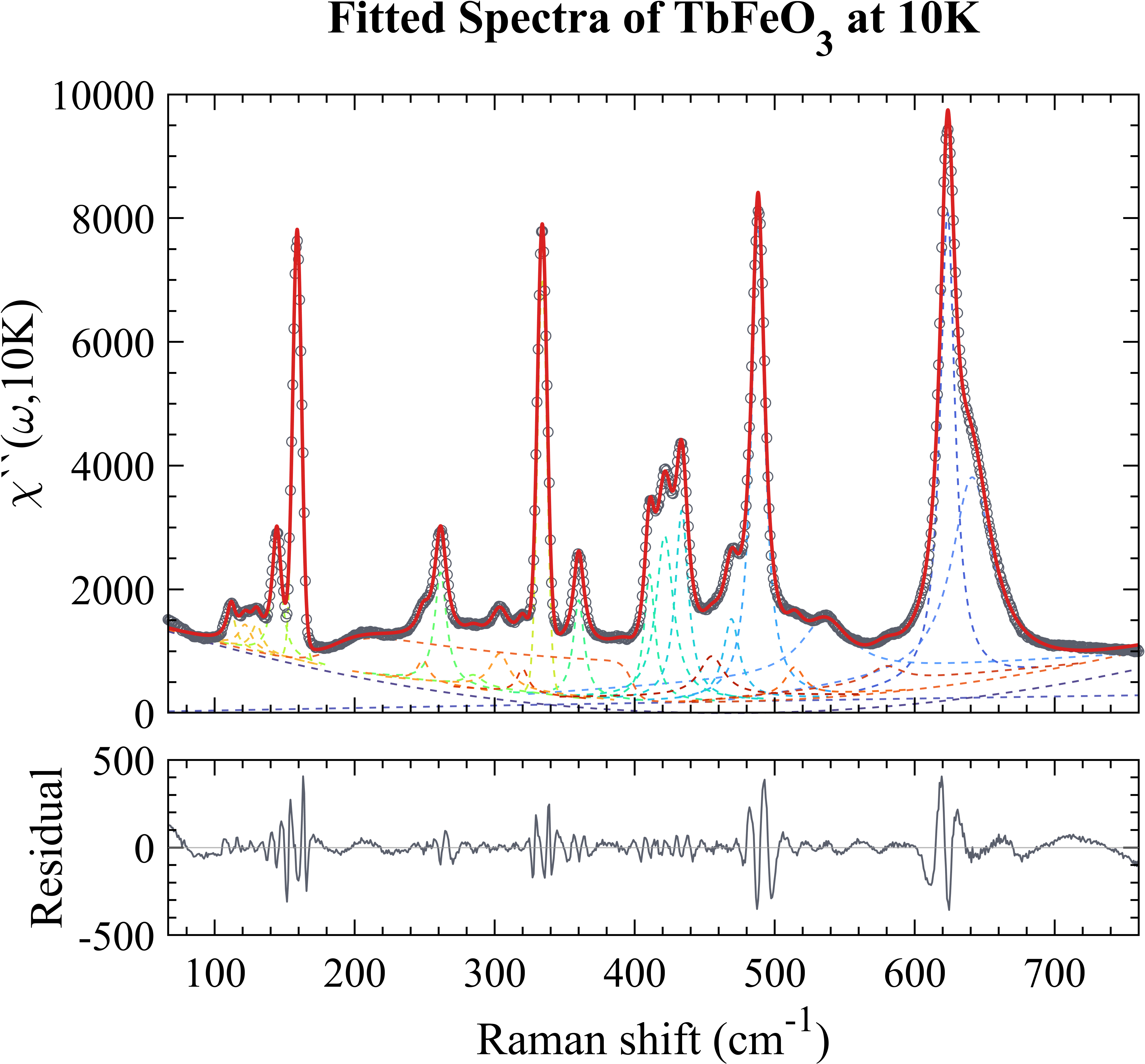}
  \caption{Fit of the TbFeO$_3$ spectrum at 10~K with \RS: Bose-corrected data (open circles), individual components (dashed), and total fit (solid). The lower panel shows the residual, data minus fit.}
  \label{fig:tfo10K}
\end{figure}

Figure~\ref{fig:tfo10K} shows the fit at 10~K.
The model follows the data across the whole range ($R^2 = 0.997$, $\chi^2_\nu = 2.5$), and the residual shows no systematic structure beyond small features at the strongest peaks.

\begin{figure}[t]
  \centering
  \figfile[0.49\linewidth]{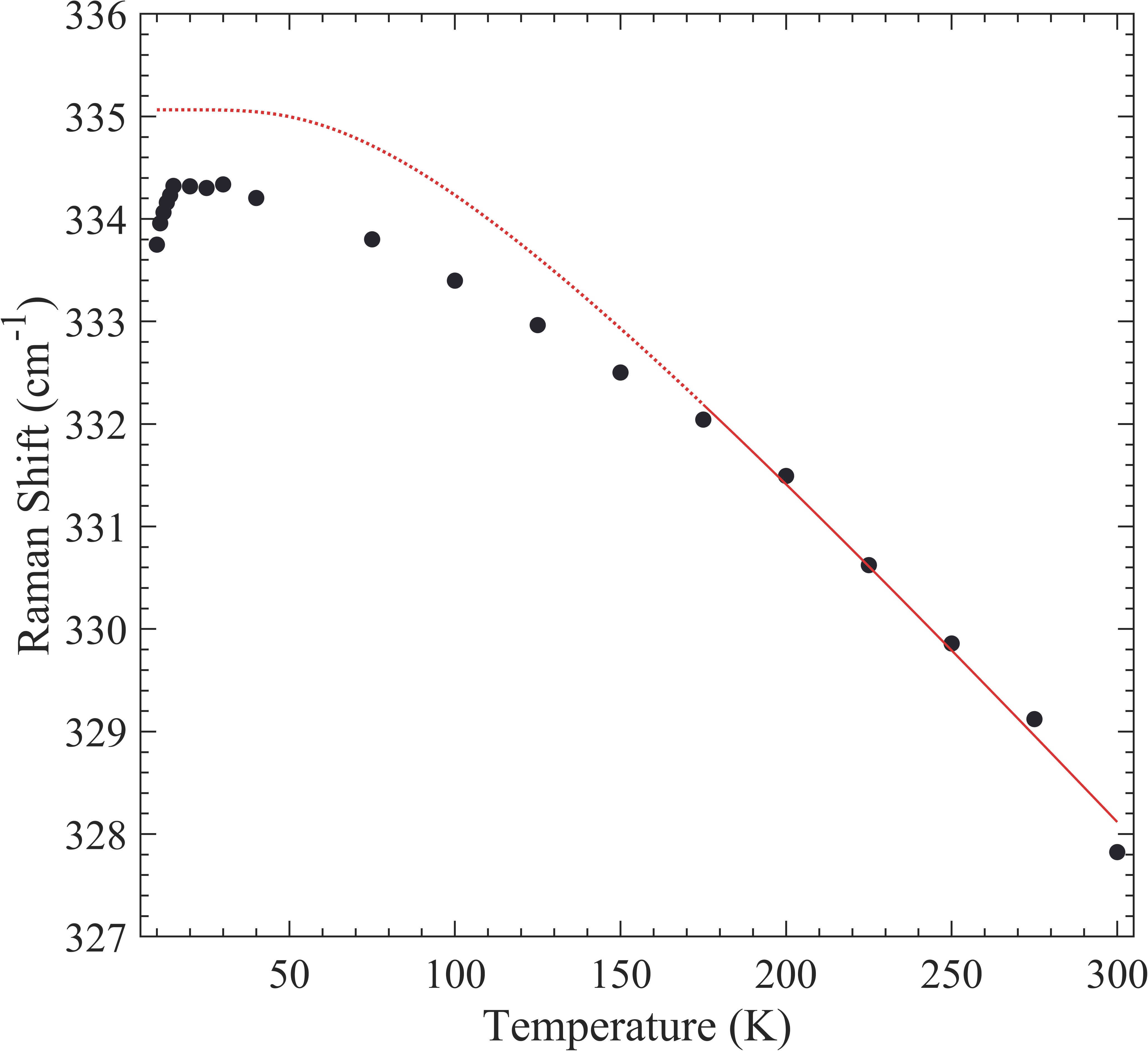}\hfill
  \figfile[0.49\linewidth]{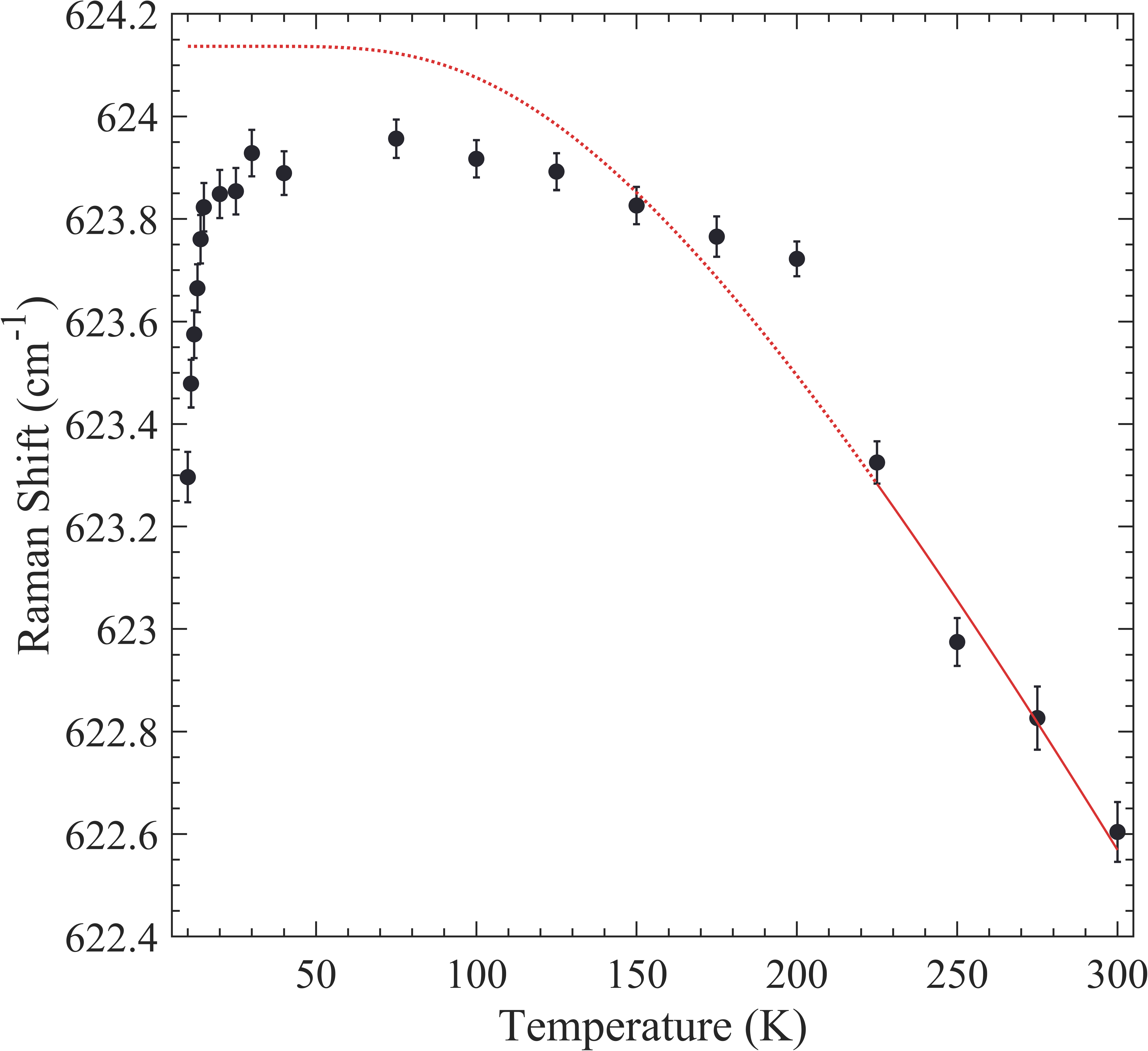}
  \par\vspace{0.2cm}
  \figfile[0.49\linewidth]{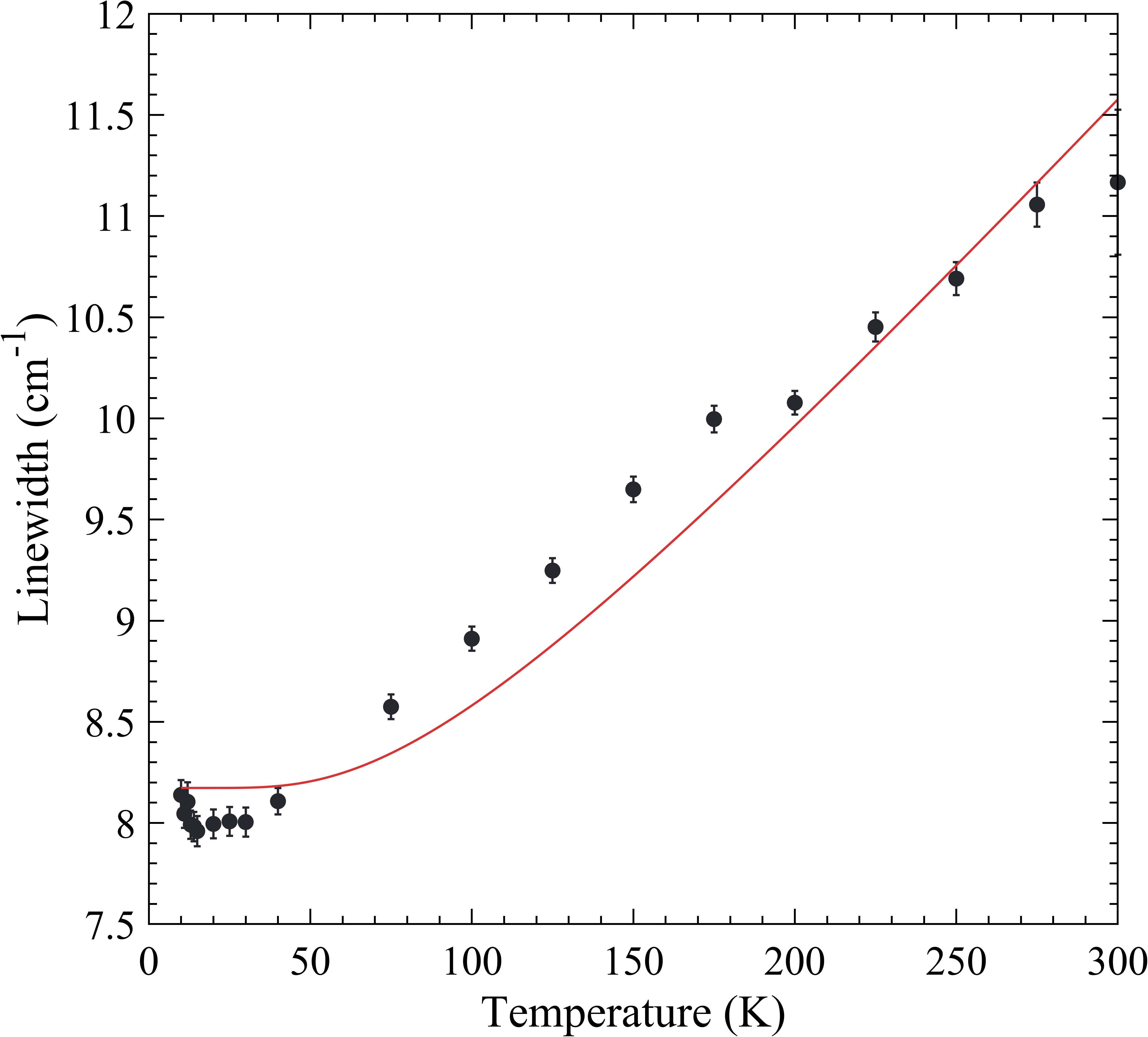}\hfill
 \figfile[0.49\linewidth]{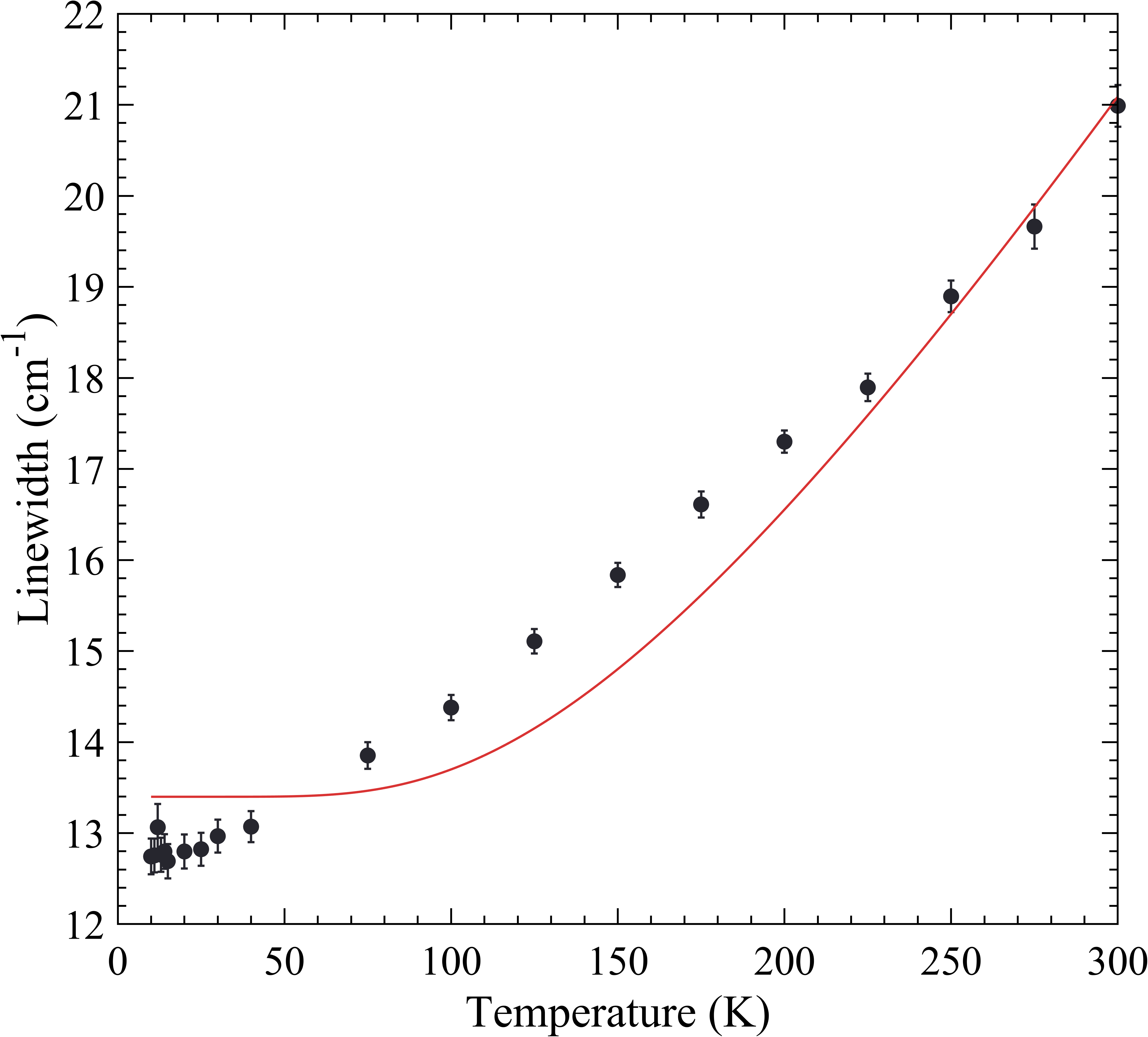}
  \caption{Position and Linewidth of the TbFeO$_3$ modes at 334~\cm\ (left) and 624~\cm\ (right) against temperature, with fit uncertainties as error bars where larger than the symbols. Solid lines are Klemens fits, Eq.~\eqref{eq:klemensw} with $D = 0$, over 175-300~K (left) and 225-300~K (right) for Raman Shift fitting; dotted lines extend the fits to low temperature.}
  \label{fig:tfoT}
\end{figure}

Figure~\ref{fig:tfoT} shows the positions of the modes at 334 and 624~\cm\ against temperature, with fits of Eq.~\eqref{eq:klemensw} in the Klemens form ($D = 0$).
At high temperature both modes soften, as expected from anharmonic decay.
Fitting above 175 and 225~K gives $\omega_0 = 339.4 \pm 0.5$ and $626.9 \pm 0.5$~\cm\ and $C = 4.4 \pm 0.2$ and $2.7 \pm 0.4$~\cm.
Below these ranges the positions lie under the anharmonic curve, and below about 30~K both modes soften on cooling; this behavior is outside the scope of this demonstration, similarly linewidth fitted using Eq. (\ref{eq:klemensg}) with $ B = 0$.

% =====================================================================
%  IX  DISCUSSION
% =====================================================================
\section{Discussion}
\label{sec:discussion}

% ---------------------------------------------------------------------
\subsection{Relation to existing workflows}

Table~\ref{tab:comparison} compares \RS\ with existing Raman analysis tools\cite{Kizilov2026,Georgiev2025,Wojdyr2010}.
These tools offer well-established methods for preprocessing, calibration and peak fitting.
\RS\ brings these steps together with the analysis of whole spectral series, mode tracking, uncertainty estimation and physical models in a single framework.
Its main aim is to extract and interpret Raman observables as an experimental parameter is varied, rather than to characterise individual spectra.

\begin{table*}[t]
  \centering
  \caption{\RS\ compared with recent open Raman workflows and a general fitting program.}
  \label{tab:comparison}
  \footnotesize
  \resizebox{\textwidth}{!}{%
  \begin{tabular}{lllll}
    \toprule
                           & Kizilov \emph{et al.}\cite{Kizilov2026} & ramanchada2\cite{Georgiev2025} & Fityk\cite{Wojdyr2010} & \RS \\
    \midrule
    Intended use           & Single spectra, molecular and polymer samples   & Inter-instrument harmonisation & General peak fitting  & Series vs.\ $T$, $P$, $B$, time or position \\
    Background             & ALS / IARPLS, subtracted            & Baseline removal               & Fitted (user)         & Continua fitted, optionally held $\le$ data; optional arPLS/ALS subtraction \\
    Axis calibration       & --                                  & Yes (core feature)             & Manual                & Fitted standard line(s) \\
    Intensity response     & --                                  & Yes                            & --                    & White light, lamp emission if known \\
    Bose--Einstein factor  & --                                  & --                             & --                    & Per spectrum, CODATA constant \\
    Lineshapes             & Voigt                               & Several                        & Many                  & Lorentzian, Voigt, Fano, DHO, BWF, \ldots \\
    Parameter errors       & Not reported                        & Partial (centroid s.d.)        & Yes                   & Covariance, \emph{at bound} flag \\
    Series and tracking    & --                                  & --                             & --                    & Sequential seeding, jump and quality flags \\
    Physical models        & --                                  & --                             & User formulas         & Anharmonic, order parameter, spectral weight, user-defined \\
    Provenance on disk     & --                                  & Processing history, NeXus      & --                    & Settings beside every output \\
    Interface, language    & Scripts, Python                     & Orange add-on, Python          & GUI, C++              & GUI and scripts, MATLAB \\
    \bottomrule
  \end{tabular}%
  }
\end{table*}

% ---------------------------------------------------------------------
\subsection{Limitations}

Some limitations remain.
The corrections act on the intensities only, so uncertainties enter at the fitting stage and are not carried through the preprocessing.
The Bose correction uses the nominal sample temperature and does not account for laser heating.
Proprietary binary file formats are not yet read directly and must first be exported as text.
Finally, \RS\ requires MATLAB; a Python version is under development.

% =====================================================================
%  X  CONCLUSIONS, then unnumbered back matter
% =====================================================================
\section{Conclusions}

Writing the measured spectrum as Eq.~\eqref{eq:meas} turns preprocessing into the approximate inversion of a calibrated forward measurement model, in which each step removes one named factor using a recorded reference.
The remaining Raman response is fitted with phonon lineshapes on physically motivated continua, with uncertainties and bound flags for every parameter, and sequential seeding carries each mode through the series.
The resulting temperature dependences are then analysed with anharmonic and order-parameter models.
The main contributions are this step-by-step correction of the measurement model, the joint constrained fitting of phonons and continua, the tracking and diagnostics of modes across a series, built-in and user-defined physical trend models, and a project structure that keeps references, settings, plotted data and reports together.
On synthetic series, the workflow recovers known anharmonic and critical parameters and flags a fitted transition that is not supported by enough data above and below $T_c$; applied to an earlier analysis, it revealed processing errors that the original output did not show.

\section*{Software and data availability}

\RS\ Version 1.0.0 source code, installer and tests are available at {https://github.com/RamanSuite} under the MIT license.
The TbFeO$_3$ raw data and the complete project folder are available at https://doi.org/10.5281/zenodo.25659827.

\section*{Acknowledgements}

We acknowledge support from the Department of Physics and the Central Research Facility, IIT Delhi. K.S. acknowledges research grants from DST, India (INSPIRE Faculty Fellowship), ANRF, India (Core Research Grant), and BRNS, India (YSRP grant). S.F. acknowledges a PhD fellowship under the INSPIRE scheme of DST, India.

% =====================================================================
%  Supplemental material
% =====================================================================
\section*{Supplementary Material}

The Supplementary Material contains the equations and conventions, the component library with default bounds, the synthetic benchmarks including the truncated critical fit, the calibration and response reference data, the reconstruction of the earlier analysis, the TbFeO$_3$ fit tables, the project-folder schema with an example \texttt{settings.json}, and a script that reproduces the main-text figures.

\begin{figure}[h]
  \centering
  \resizebox{\columnwidth}{!}{% Fig. -- what is kept for one analysis, in plain words (column width).
{\sffamily\small
\setlength{\tabcolsep}{7pt}
\renewcommand{\arraystretch}{1.25}
\begin{tabular}{@{}l l@{}}
\textcolor{rsaccent}{\textbf{Folder}} & \textcolor{rsaccent}{\textbf{What it keeps}} \\
\hline
01 Raw Data       & the spectra as measured, and the reference spectra \\
02 Data Corrected & the spectra after each correction \\
03 Fitting        & the fitted peaks of every spectrum \\
04 Physics        & the temperature-dependence fits \\
05 Figures        & each figure with the numbers behind it \\
06 Report         & the written draft \\
Archive           & earlier results that were replaced \\
\end{tabular}}
}
  \caption{Project folder of one analysis: the corrected spectra, fits, physics results, figures and report, each with the settings that produced it.}
  \label{fig:tree}
\end{figure}

\begin{lstlisting}[language=Matlab,caption={Scripted equivalent of the workflow.}]
% ---- read -----------------------------------------------------------
[S, report] = raman.io.scanFolder("raw/", Pattern="*.txt", SortBy="Temperature");
dark      = raman.io.read("dark.txt");
si        = raman.io.read("si.txt");
white     = raman.io.read("white.txt");
whiteDark = raman.io.read("white_dark.txt");

% ---- remove the instrumental factors of Eq. (1) ---------------------
S = raman.correct.darkSubtract(S, dark);                       % D_i
[~, cal] = raman.correct.calibrateAxis(si, Reference=si, Known=520.7, ...
                                       Method="voigt", Window=[512 530]);
S = raman.correct.calibrateAxis(S, Offset=cal.offset);         % delta
R = raman.correct.instrumentResponse(white, Dark=whiteDark, ...
                                     PlateauAbove=125, FloorScale=0.7);
S = raman.correct.applyResponse(S, R);                         % R(omega)
S = raman.correct.boseCorrect(S);                              % n + 1

% ---- fit chi'' through the series -----------------------------------
M = raman.fit.Model();
M = M.add("lorentzian", Label="ph1", P0=[195 500 8]);
M = M.add("lorentzian", Label="ph2", P0=[233 300 12]);
M = M.add("quadratic");
F = raman.fit.fitSet(S, M, Range=[150 400], Order="ascending", ...
                     Seed="previous", Background="le");

% ---- temperature dependence and order parameter ---------------------
K  = raman.peaks.track(F);
Rw = raman.physics.anharmonic(K, "ph1", "Centre", Range=[175 300]);
W  = raman.physics.spectralWeight(S, Region=[180 232], Baseline="linear", ...
                                  Reference=300);
Ro = raman.physics.orderParameter(W, "", "Delta", Model="landau");
\end{lstlisting}

% =====================================================================
%  References
% =====================================================================
\bibliographystyle{apsrev4-2}
\bibliography{references}

\end{document}